\documentclass[a4paper,11pt]{article}
\pdfoutput=1 

\usepackage{silence}
\usepackage{jheppub}
\usepackage{subcaption}
\usepackage{float}
\usepackage{relsize}
\usepackage{fontenc}
\usepackage{amsmath,amsfonts,amssymb,bm}
\usepackage{tabularx}
\usepackage{tabularray}
\usepackage{array}
\usepackage{makecell}
\usepackage{fontawesome}
\usepackage{cellspace} % add in preamble
\usepackage{nicematrix}
\usepackage{placeins}
\usepackage{adjustbox}
\usepackage{tikz}
\usepackage{slashed}
\usepackage{pgfplots}
\usepackage{mathtools}
\usepackage{siunitx}
\usepackage{physics}
\usepackage[compat=1.1.0]{tikz-feynman}
\usepackage[T1]{fontenc}
\usepackage{multirow}
\usepackage{listings}
\usepackage{tabularx}
\usepackage{enumitem} 
\usepackage[ruled,vlined]{algorithm2e}
\usepackage{booktabs}
\usepackage{cleveref}
  \tikzfeynmanset{
  double line/.style={
    draw,
    double distance=0.7pt, % separation between the two lines
    line width=0.4pt
  }
}

\def\({\left(} 
\def\){\right)}

\newcommand\rmd { {\rm d} }

\tikzset{graviton/.style={decorate, decoration={snake, amplitude=.6mm, segment length=1.5mm, pre length=.3mm, post length=.3mm}, double}}

\usepackage{xcolor}
\xdefinecolor{redviolet}{RGB}{228,38,207}
\xdefinecolor{brickred}{RGB}{220,60,66}
\xdefinecolor{bluscuro}{RGB}{51,51,179}

\usepackage{hyperref}

\preprint{RBI-ThPhys-2026-40}

\title{\boldmath Radiative Bhabha scattering at NLOPS accuracy for tagged and untagged configurations}

\author[a]{Carlo M. Carloni Calame,}
\author[b, a]{Marco Ghilardi,}
\author[c]{Andrea Gurgone,}
\author[b, a]{Guido Montagna,}
\author[d,e]{Mauro Moretti,}
\author[a]{Oreste Nicrosini,}
\author[a,f]{Fulvio Piccinini,}
\author[g,b,a]{and Francesco P. Ucci}

\affiliation[a]{INFN, Sezione di Pavia, Via A. Bassi 6, 27100 Pavia, Italy}
\affiliation[b]{Dipartimento di Fisica ``Alessandro Volta'', Universit\`a di Pavia, Via A. Bassi 6, 27100 Pavia, Italy}
\affiliation[c]{Division of Theoretical Physics, Ru{\dj}er Bo\v{s}kovi\'{c} Institute, Bijeni\v{c}ka Cesta 54, 10000, Zagreb, Croatia}
\affiliation[d]{Dipartimento di Fisica e Scienze della Terra, Universit\`a di Ferrara, Via Saragat 1, 44122 Ferrara, Italy}
\affiliation[e]{INFN, Sezione di Ferrara, Via Saragat 1, 44122 Ferrara, Italy}
\affiliation[f]{INFN, Galileo Galilei Institute for Theoretical Physics, Largo E. Fermi 2, 50125 Firenze, Italy}
\affiliation[g]{Theoretische Physik 1, Center for Particle Physics Siegen, and Cluster of Excellence ``Color meets
Flavor'', Universität Siegen, Walter-Flex-Str. 3, 57068 Siegen, Germany}

\emailAdd{carlo.carloni.calame@pv.infn.it}
\emailAdd{marco.ghilardi01@universitadipavia.it}
\emailAdd{andrea.gurgone@irb.hr}
\emailAdd{guido.montagna@unipv.it}
\emailAdd{mauro.moretti@unife.it}
\emailAdd{oreste.nicrosini@pv.infn.it}
\emailAdd{fulvio.piccinini@pv.infn.it}
\emailAdd{francesco.ucci@uni-siegen.de}

\abstract{
Radiative Bhabha scattering is a process of great interest for particle physics at present and future $e^+ e^-$ colliders, as it is a background to radiative return measurements and searches for dark sector signatures. It is also highly relevant for 
precision luminosity measurements. For all these experimental studies, precise calculations and fully-fledged event generators are needed. We compute the full set of next-to-leading order (NLO) photonic corrections matched with leading-logarithmic resummation and we describe the dynamics of multiple photon emission in terms of exact matrix elements, retaining full mass dependence. We combine these ingredients into a QED Parton Shower (PS) approach to provide predictions for $e^+ e^- \to e^+ e^-\gamma$ at NLOPS accuracy. We show numerical results according to event selection criteria for a wide range of measurements at $e^+ e^-$ colliders, where also one or both fermions are emitted at very small angles and escape detection. Our calculation is implemented in an updated version of the Monte Carlo event generator \textsc{BabaYaga@NLO}, that can be used for fully exclusive simulations and data interpretation at lepton colliders.
}


\begin{document} 
\maketitle

\flushbottom

\section{Introduction}
\label{sec:intro}

Radiative Bhabha scattering is a process of particular relevance for many physics goals at present and future $e^+ e^-$ colliders.

At existing $e^+ e^-$ colliders with centre-of-mass (c.m.) energy at the GeV scale (flavour factories), the radiative Bhabha process $e^+ e^- \to e^+ e^-\gamma$ is a prominent background to the measurement of the 
pion form factor using the method of initial-state radiation~\cite{BaBar:2012bdw,BaBar:2026jzp,BaBar:2026pic,BESIII:2015equ,KLOE:2004lnj,KLOE:2008fmq,KLOE:2010qei,KLOE:2012anl}, as its cross section is significantly larger than the signal cross section and, therefore, electron tracks need to be suppressed. If at least one charged particle and a photon are detected, the $e^+ e^- \to e^+ e^-\gamma$ process at flavour factories is also a background to the inclusive measurement via radiative return of hadron production~\cite{Lenz:2024vse}.
Radiative Bhabha scattering is a background to dark sector signatures as well, such as the search for a dark photon $A^{\prime}$ in the reaction $e^+ e^- \to A^{\prime} \gamma$, followed by the decay 
$A^{\prime} \to 
e^+ e^-$ in the detector~\cite{BaBar:2014zli,Anastasi:2015qla}. When the signature is given by only one hard photon, it is also a background to $e^+ e^- \to A^{\prime} \gamma$ and $e^+ e^- \to a \gamma$ (where 
$a$ is an axion-like particle), with $A^{\prime}, a$ decaying into an invisible final state~\cite{BaBar:2017tiz,DePietro:2018sgg,
Kalinowski:2022tlq,BESIII:2022oww}.

Moreover, both at present and future lepton colliders, $e^+ e^- \to e^+ e^-\gamma$ constitutes an essential part, $i.e.$ the hard-bremsstrahlung contribution, of the QED corrections to Bhabha scattering $e^+ 
e^- \to e^+ e^-$, which is the primary process for the precision measurement of the collider 
luminosity~\cite{Montagna:1998sp,WorkingGrouponRadiativeCorrections:2010bjp,Jadach:2018jjo,BESIII:2024lbn,Belle-II:2024vuc,deBlas:2024bmz}.
Radiative Bhabha scattering by itself is also under consideration as a possible luminosity monitoring process at present and future $e^+ e^-$ colliders, as an alternative to elastic Bhabha scattering and two-photon production~\cite{Wilson_cern2026,Aliberti:private}. Finally, the radiation showers produced by the $e^+ e^- \to e^+ e^-\gamma$ process have a significant impact on the beam dynamics and functioning of the machine elements, possibly affecting
their performance and lifetime~\cite{Brandt:2000xk,Ohnishi:2013fma,Oide:2016mkm,CEPCStudyGroup:2018ghi,Natochii:2023thp,Boscolo:2025ntr,Frasca:2026ick}.

Given the accuracy of the above experimental measurements, high-precision predictions for radiative Bhabha scattering are highly demanded. They must be provided according to different event selection criteria, that also include challenging kinematical configurations where an electron and/or a positron are emitted at very small or even vanishing angles.

There is a vast body of literature about radiative corrections and Monte Carlo (MC) codes for Bhabha scattering. Examples of MC event generators that are used in many of the studies mentioned above to simulate $e^+ e^-$ production with a hard photon in the final state are 
\textsc{BabaYaga@NLO}~\cite{Balossini:2006wc,Balossini:2008xr,Budassi:2024whw,Budassi:2026lmr}, 
\textsc{BHLUMI}~\cite{Jadach:1991by,Jadach:1995pd,Jadach:1996is}, \textsc{BHWIDE}~\cite{Jadach:1995nk} and 
\textsc{MCGPJ}~\cite{Arbuzov:2005pt}. However, these codes were specifically developed to simulate events for 
$2 \to 2$ Bhabha scattering and none of them includes exact next-to-leading order (NLO) QED corrections to 
$e^+ e^- \to e^+ e^-\gamma$ combined with higher-order leading logarithmic (LL) contributions. The aim of this work is to fill this gap in the literature, by computing the full set of NLO photonic corrections matched to multiphoton emission to radiative Bhabha scattering. 

Early calculations of differential and total cross sections of radiative Bhabha scattering can be found in~\cite{Altarelli:1964ga,Baier:1966jf,Baier:1968fb,
PhysRev.154.1601,PhysRev.187.1950,
Altarelli:1973hm,Berends:1973jb,Baier:1980kx}. The leading-order (LO) matrix element for 
$s$- and $t$-channel contributions to $e^+ e^- \to e^+ e^-\gamma$, including finite-mass correction terms of order $m_e^2 / E^2$ ($m_e$ and 
$E$ being the electron mass and beam energy, respectively), was computed by the CALKUL collaboration in~\cite{Berends:1981uq}. In the situation where one or both fermions are scattered in the very forward direction, the result of the CALKUL collaboration is inapplicable,  because the overlapping of the radiation cones from the incoming and outgoing electron requires to
take into account also quartic and sextic mass terms. The computation of the LO matrix element of $t$-channel diagrams associated with electron (positron) radiation, including up to $O(m_e^6)$ 
terms, was performed in~\cite{Greco:1993hb,Kleiss:1993sd}\footnote{The analytic formula for the full amplitude of radiative Bhabha scattering in the
electroweak theory by keeping the electron mass exactly 
was later derived in~\cite{Tobimatsu:2001kb}.} and implemented in the programs described in~\cite{Montagna:1993yy,Kleiss:1994wq}. In particular, the generator \textsc{BBBREM}~\cite{Kleiss:1994wq} is the code typically used in the studies of beam dynamics. Other generators that can provide predictions for radiative Bhabha scattering
where one or both fermions are emitted along the beam pipe and escape detection
are \textsc{TEEGG}~\cite{Karlen:1987vk} and \textsc{RABHAT}~\cite{Tobimatsu:1989yv}.

Partial results for the NLO QED corrections to hard 
bremsstrahlung in Bhabha scattering were obtained in~\cite{Arbuzov:1995qd,Jadach:1995hy,Ward:1998ht}, as the $O(\alpha)$ contributions to single photon emission are a part of the next-to-next-to-leading order (NNLO) corrections to Bhabha scattering. These computations were performed for $t$-channel Bhabha scattering, which was the dominant contribution in the small-angle luminosity regime at LEP. The exact one-loop QED corrections to $e^+ e^- \to e^+ e^-\gamma$ were first computed in~\cite{Actis:2009uq}. NLO predictions for radiative Bhabha scattering can be obtained from the MC code \textsc{McMule}~\cite{Banerjee:2020rww,Banerjee:2021mty}, as documented in~\cite{Aliberti:2024fpq}.

However, as already remarked, the contribution due to multiple photon emission on top of NLO corrections is still unknown. It is likely to be relevant since in $e^+ e^- \to e^+ e^-\gamma$ initial-state radiation (ISR) and final-state radiation (FSR) are equally important. In this paper, we compute for the first time the complete NLO corrections matched to LL resummation and we include multiphoton contributions in terms of exact matrix elements computed with the \textsc{ALPHA} algorithm~\cite{Caravaglios:1995cd}, retaining full mass dependence. We implement these ingredients into a QED Parton Shower (PS) framework to provide predictions at NLOPS accuracy. In this respect, our work extends the results recently obtained by us for the $s$-channel radiative processes 
$e^+ e^- \to X^+ X^- \gamma$, with $X = \{\mu, \pi \}$~\cite{Budassi:2026lmr}\footnote{Recently, precise predictions for radiative processes were obtained independently in~\cite{Price:2026qop,Delorme:2026qbm,Dave:2026cqi}.}. 

We sample all the relevant peaking structures due to fermion scattering at very small angles and collinear photon emission, allowing us to describe configurations where one or
both fermions escape detection.
For these particular configurations, our results provide the first predictions including the exact NLO corrections matched to QED resummation and multiple hard radiation. 

The calculation presented in this
work is implemented in the updated version v2.2.0 of \textsc{BabaYaga@NLO}, which
will be publicly available on \href{https://github.com/cm-cc/BabaYagaNLO}{GitHub \faGithub}.

The rest of the paper is organised as follows. In Sec.~\ref{sec:th} we describe our theoretical
approach. We first present the calculation of the exact NLO QED corrections to
$e^+e^-\to e^+e^-\gamma$ (Sec.~\ref{subsec:fix-ord}) and their matching to multiphoton emission (Sec.~\ref{subsec:NLOPS}). In Sec.~\ref{sec:numerical-results} we show our numerical results.
After defining the event selections and the observables of interest in Sec.~\ref{sec:inp-dist-sel},
we validate our calculation through a tuned comparison with \textsc{McMule} at NLO and show exclusive observables for three-photon emission in Sec.~\ref{sec:validation}. We then provide
predictions at NLOPS accuracy for different event selection criteria in Sec.~\ref{sec:subsec-numerical}. 
We focus on c.m. energies of interest for experiments at flavour factories, where the theoretical contributions presently neglected in our approach, {\it i.e.} $Z$-exchange contributions and electroweak corrections, are small and are ignored in this study. However, the present version of \textsc{BabaYaga@NLO} can also be used for those studies at high energies where the QED dynamics of $t$-channel photon scattering largely dominates, such as preliminary luminosity monitoring simulations at FCC-ee and similar lepton colliders.
The conclusions of our work are drawn in
Sec.~\ref{sec:conc}.

\section{Theoretical approach}
\label{sec:th}
In this Section, we describe the theoretical ingredients of our calculation of radiative Bhabha
scattering at NLOPS accuracy. Our approach follows the strategy adopted in
\textsc{BabaYaga@NLO} for Bhabha scattering~\cite{Balossini:2006wc} and recently extended by us
to the $s$-channel radiative processes $e^+e^-\to X^+X^-\gamma$~\cite{Budassi:2026lmr}. In comparison with the latter case, radiative Bhabha
scattering requires a dedicated treatment because of the strongly peaking behaviour of the $t$-channel contribution, as discussed in the following.
In Sec.~\ref{subsec:fix-ord} we present the calculation of the exact NLO QED corrections to
$e^+e^-\to e^+e^-\gamma$, while in Sec.~\ref{subsec:NLOPS} we describe how they are matched to higher-order effects, including multiple photon emission through exact $n$-photon matrix elements.

\subsection{Fixed-order calculation}
\label{subsec:fix-ord}
\begin{figure}[htbp]
  \centering
  \tikzfeynmanset{every vertex={dot,minimum size=0pt}}
  % ================= tree level =================
  % (a) s-channel, ISR
  \begin{subfigure}[b]{0.24\textwidth}\centering
  \begin{tikzpicture}[scale=0.78]
    \begin{feynman}
      \vertex (a) at (0,1.6) {$e^-$};
      \vertex (b) at (0,-1.6) {$e^+$};
      \vertex (c) at (3.6,1.6) {$e^-$};
      \vertex (d) at (3.6,-1.6) {$e^+$};
      \vertex (v1) at (1.15,0);
      \vertex (v2) at (2.45,0);
      \vertex (i) at (0.782,0.512);
      \vertex (g) at (1.432,1.638) {$\gamma$};
      \diagram*{
        (a) -- [with arrow=0.38] (v1),
        (v1) -- [fermion] (b),
        (v1) -- [photon] (v2),
        (d) -- [fermion] (v2),
        (v2) -- [fermion] (c),
        (i) -- [photon] (g),
      };
    \end{feynman}
    \path[use as bounding box] (-0.45,-2.0) rectangle (4.05,2.6);
  \end{tikzpicture}
  \caption{}
  \end{subfigure}\hfill
  % (b) s-channel, FSR
  \begin{subfigure}[b]{0.24\textwidth}\centering
  \begin{tikzpicture}[scale=0.78]
    \begin{feynman}
      \vertex (a) at (0,1.6) {$e^-$};
      \vertex (b) at (0,-1.6) {$e^+$};
      \vertex (c) at (3.6,1.6) {$e^-$};
      \vertex (d) at (3.6,-1.6) {$e^+$};
      \vertex (v1) at (1.15,0);
      \vertex (v2) at (2.45,0);
      \vertex (i) at (2.818,0.512);
      \vertex (g) at (2.168,1.638) {$\gamma$};
      \diagram*{
        (a) -- [fermion] (v1),
        (v1) -- [fermion] (b),
        (v1) -- [photon] (v2),
        (d) -- [fermion] (v2),
        (v2) -- [with arrow=0.62] (c),
        (i) -- [photon] (g),
      };
    \end{feynman}
    \path[use as bounding box] (-0.45,-2.0) rectangle (4.05,2.6);
  \end{tikzpicture}
  \caption{}
  \end{subfigure}\hfill
  % (c) t-channel, ISR
  \begin{subfigure}[b]{0.24\textwidth}\centering
  \begin{tikzpicture}[scale=0.78]
    \begin{feynman}
      \vertex (a) at (0,1.6) {$e^-$};
      \vertex (b) at (0,-1.6) {$e^+$};
      \vertex (c) at (3.6,1.6) {$e^-$};
      \vertex (d) at (3.6,-1.6) {$e^+$};
      \vertex (v1) at (1.8,0.8);
      \vertex (v2) at (1.8,-0.8);
      \vertex (i) at (1.224,1.056);
      \vertex (g) at (1.874,2.182) {$\gamma$};
      \diagram*{
        (a) -- [with arrow=0.38] (v1) -- [fermion] (c),
        (d) -- [fermion] (v2) -- [fermion] (b),
        (v1) -- [photon] (v2),
        (i) -- [photon] (g),
      };
    \end{feynman}
    \path[use as bounding box] (-0.45,-2.0) rectangle (4.05,2.6);
  \end{tikzpicture}
  \caption{}
  \end{subfigure}\hfill
  % (d) t-channel, FSR
  \begin{subfigure}[b]{0.24\textwidth}\centering
  \begin{tikzpicture}[scale=0.78]
    \begin{feynman}
      \vertex (a) at (0,1.6) {$e^-$};
      \vertex (b) at (0,-1.6) {$e^+$};
      \vertex (c) at (3.6,1.6) {$e^-$};
      \vertex (d) at (3.6,-1.6) {$e^+$};
      \vertex (v1) at (1.8,0.8);
      \vertex (v2) at (1.8,-0.8);
      \vertex (i) at (2.376,1.056);
      \vertex (g) at (1.726,2.182) {$\gamma$};
      \diagram*{
        (a) -- [fermion] (v1) -- [with arrow=0.62] (c),
        (d) -- [fermion] (v2) -- [fermion] (b),
        (v1) -- [photon] (v2),
        (i) -- [photon] (g),
      };
    \end{feynman}
    \path[use as bounding box] (-0.45,-2.0) rectangle (4.05,2.6);
  \end{tikzpicture}
  \caption{}
  \end{subfigure}
  \caption{Representative tree-level diagrams for
    $e^+e^-\to e^+e^-\gamma$ in the $s$-channel (a,b) and $t$-channel
    (c,d) topologies, with the photon emitted from an initial-state (a,c)
    or a final-state (b,d) leg.}
  \label{fig:treelevel}
\end{figure}
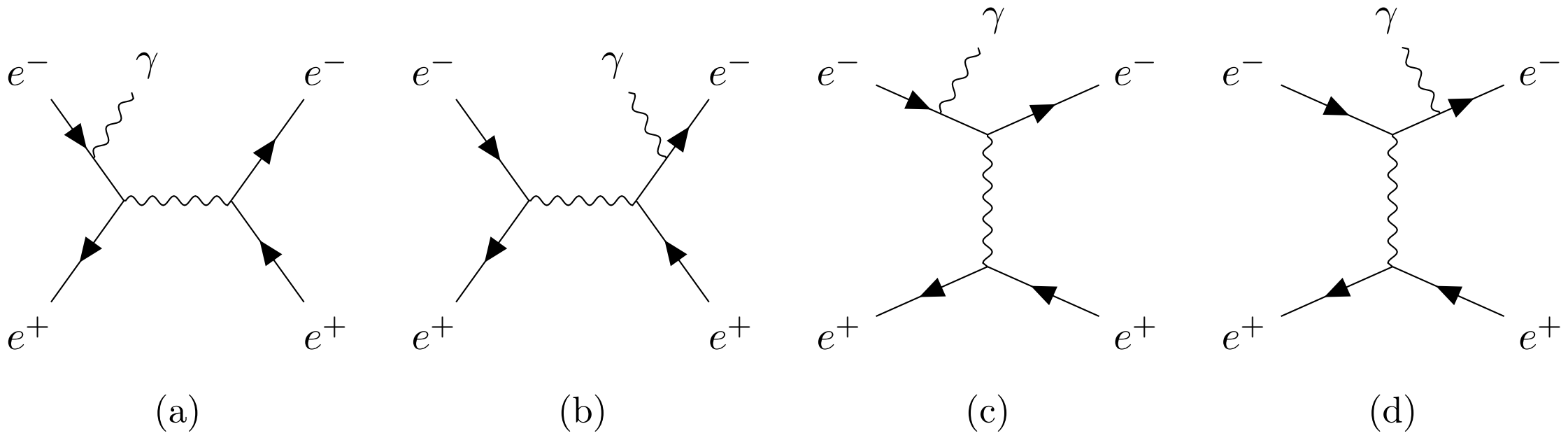

\begin{figure}[htbp]
  \centering
  \tikzfeynmanset{every vertex={dot,minimum size=0pt}}
  % ================= one loop =================
  % (a) vertex correction, s-channel
  \begin{subfigure}[b]{0.24\textwidth}\centering
  \begin{tikzpicture}[scale=0.78]
    \begin{feynman}
      \vertex (a) at (0,1.6) {$e^-$};
      \vertex (b) at (0,-1.6) {$e^+$};
      \vertex (c) at (3.6,1.6) {$e^-$};
      \vertex (d) at (3.6,-1.6) {$e^+$};
      \vertex (v1) at (1.15,0);
      \vertex (v2) at (2.45,0);
      \vertex (i) at (0.782,0.512);
      \vertex (l1) at (3.025,0.8);
      \vertex (l2) at (3.025,-0.8);
      \vertex (g) at (1.432,1.638) {$\gamma$};
      \diagram*{
        (a) -- [with arrow=0.38] (v1),
        (v1) -- [fermion] (b),
        (v1) -- [photon] (v2),
        (d) -- (l2) -- [fermion] (v2) -- [fermion] (l1) -- (c),
        (l1) -- [photon, half left, looseness=1.3] (l2),
        (i) -- [photon] (g),
      };
    \end{feynman}
    \path[use as bounding box] (-0.45,-2.0) rectangle (4.05,2.6);
  \end{tikzpicture}
  \caption{}
  \end{subfigure}\hfill
  % (b) vertex correction, t-channel
  \begin{subfigure}[b]{0.24\textwidth}\centering
  \begin{tikzpicture}[scale=0.78]
    \begin{feynman}
      \vertex (a) at (0,1.6) {$e^-$};
      \vertex (b) at (0,-1.6) {$e^+$};
      \vertex (c) at (3.6,1.6) {$e^-$};
      \vertex (d) at (3.6,-1.6) {$e^+$};
      \vertex (l1) at (0.9,1.2);
      \vertex (v1) at (1.8,0.8);
      \vertex (l2) at (2.7,1.2);
      \vertex (v2) at (1.8,-0.8);
      \vertex (i) at (2.376,-1.056);
      \vertex (g) at (3.026,0.07) {$\gamma$};
      \diagram*{
        (a) -- (l1) -- [fermion] (v1) -- [fermion] (l2) -- (c),
        (l1) -- [photon, half left, looseness=1.3] (l2),
        (d) -- [with arrow=0.38] (v2) -- [fermion] (b),
        (v1) -- [photon] (v2),
        (i) -- [photon] (g),
      };
    \end{feynman}
    \path[use as bounding box] (-0.45,-2.0) rectangle (4.05,2.6);
  \end{tikzpicture}
  \caption{}
  \end{subfigure}\hfill
  % (c) pentagon, s-channel
  \begin{subfigure}[b]{0.24\textwidth}\centering
  \begin{tikzpicture}[scale=0.78]
    \begin{feynman}
      \vertex (a) at (0,1.6) {$e^-$};
      \vertex (b) at (0,-1.6) {$e^+$};
      \vertex (c) at (3.6,1.6) {$e^-$};
      \vertex (d) at (3.6,-1.6) {$e^+$};
      \vertex (u1) at (1.05,0.75);
      \vertex (i) at (1.05,0);
      \vertex (u2) at (1.05,-0.75);
      \vertex (w1) at (2.55,0.75);
      \vertex (w2) at (2.55,-0.75);
      \vertex (g) at (0.05,0) {$\gamma$};
      \diagram*{
        (a) -- [fermion] (u1) -- (i) -- (u2) -- [fermion] (b),
        (d) -- [fermion] (w2) -- (w1) -- [fermion] (c),
        (u1) -- [photon] (w1),
        (u2) -- [photon] (w2),
        (i) -- [photon] (g),
      };
    \end{feynman}
    \path[use as bounding box] (-0.45,-2.0) rectangle (4.05,2.6);
  \end{tikzpicture}
  \caption{}
  \end{subfigure}\hfill
  % (d) pentagon, t-channel
  \begin{subfigure}[b]{0.24\textwidth}\centering
  \begin{tikzpicture}[scale=0.78]
    \begin{feynman}
      \vertex (a) at (0,1.6) {$e^-$};
      \vertex (b) at (0,-1.6) {$e^+$};
      \vertex (c) at (3.6,1.6) {$e^-$};
      \vertex (d) at (3.6,-1.6) {$e^+$};
      \vertex (u1) at (1.05,0.75);
      \vertex (i) at (1.8,0.75);
      \vertex (u2) at (2.55,0.75);
      \vertex (w1) at (1.05,-0.75);
      \vertex (w2) at (2.55,-0.75);
      \vertex (g) at (1.8,1.95) {$\gamma$};
      \diagram*{
        (a) -- [fermion] (u1) -- (i) -- (u2) -- [fermion] (c),
        (d) -- [fermion] (w2) -- (w1) -- [fermion] (b),
        (u1) -- [photon] (w1),
        (u2) -- [photon] (w2),
        (i) -- [photon] (g),
      };
    \end{feynman}
    \path[use as bounding box] (-0.45,-2.0) rectangle (4.05,2.6);
  \end{tikzpicture}
  \caption{}
  \end{subfigure}
  \caption{Examples of one-loop vertex (a,b) and pentagon (c,d)
    corrections to $e^+e^-\to e^+e^-\gamma$ in the $s$-channel (a,c) and
    in the $t$-channel (b,d).}
  \label{fig:oneloop}
\end{figure}
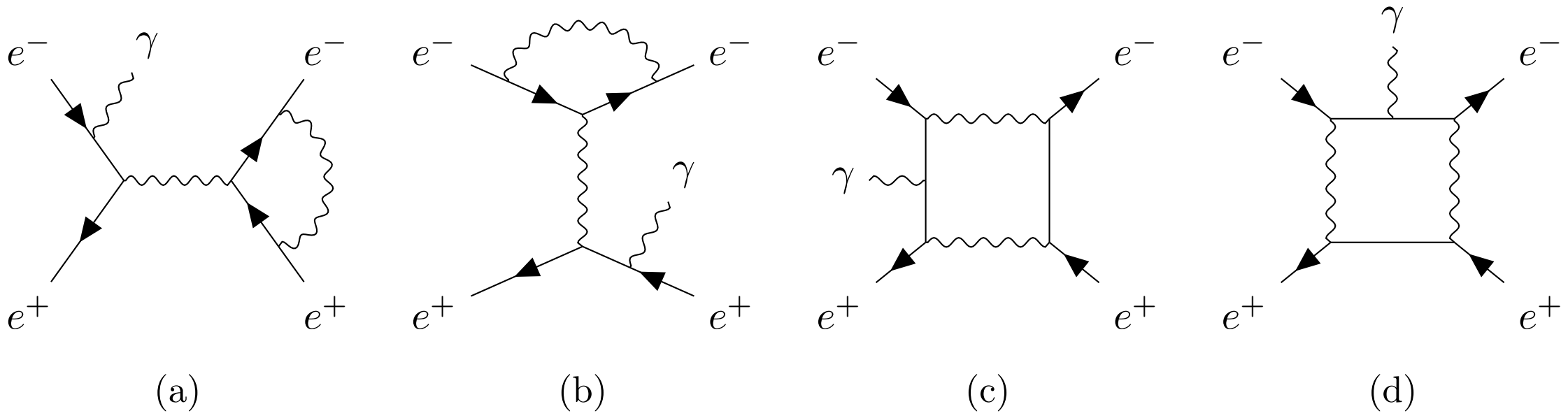
We consider the process
\begin{equation}
  e^-(p_1)\,e^+(p_2)\to e^-(p_3)\,e^+(p_4)\,\gamma(k)\,,
  \label{eq:process}
\end{equation}
whose tree-level amplitude $\mathcal{M}_1$ receives contributions from $s$- and $t$-channel
diagrams, with the photon emitted from any of the four charged legs, as shown in
Fig.~\ref{fig:treelevel}. Since the $t$-channel contribution is strongly peaked at small scattering
angles, where the momentum transfer becomes extremely small, we retain full
dependence on the electron mass in $\mathcal{M}_1$, which, together with the minimum photon
energy, acts as a physical regulator of the $t$ singularity.
 
At NLO, we split the photonic corrections into a soft+virtual (SV) and a hard contribution by
means of a phase-space slicing parameter $\varepsilon$, so that the NLO cross section reads 
\begin{equation}
\sigma_{\text{NLO}}=\int_{\Omega_\text{sig}}  (1+\mathcal{C}_\alpha)|\mathcal{M}_1|^2\dd\Phi_1+ \int_{\Omega_\text{sig}\times\Omega_\text{hard}}   |\mathcal{M}_2|^2\dd \Phi_2 \,,
\label{eq:sigmaNLO}
\end{equation}
where ${\cal M}_1$ and ${\cal M}_2$ are the LO matrix elements for single photon and two-photon emission, respectively. In Eq.~(\ref{eq:sigmaNLO}), $\Omega_\text{sig}$ is the region defined by the event selection and
$\Omega_\text{hard}$ the region where the additional photon has energy larger than
$\varepsilon\sqrt{s}/2$. The phase space for the emission of $n$ photons is given by
\begin{equation}
    \dd \Phi_n (\{p\},\{k\})= \frac{\left(2   \pi\right)^4}{\mathcal{F}\,[2(2\pi)^3]^{n+2}}\frac{\dd^3\vec p_3}{E_3}\, \frac{\dd^3\vec p_4}{E_4}
    \left (
    \prod_{i=1}^n \frac{\dd^3\vec k_i} {\omega_i}
    \right )
    \delta^{\left(4\right)}\left(p_1+p_2-p_3-p_4-\sum_{i=1}^n k_i\right) \,,
    \label{eq:phsp}
\end{equation}
with $\mathcal{F}=2s\sqrt{1-4m_e^2/s}$ being the flux factor, and the dependence on
$\varepsilon$ cancels between the two terms of Eq.~\eqref{eq:sigmaNLO}.
 
The coefficient $\mathcal{C}_\alpha$ appearing in Eq.~\eqref{eq:sigmaNLO} is the exact SV
correction at NLO, given by
\begin{equation}
    \mathcal{C}_\alpha=\frac{2\,\text{Re}\{\mathcal{M}_1^\dagger \mathcal{M}_V\}}{|\mathcal{M}_1|^2} +\frac{\alpha}{4\pi^2}\int_{\Omega_\text{soft}}\frac{\dd k_0}{k_0}\int_{4\pi} \dd \Omega_k\,\mathcal{I}\left(k,\left\{p\right\}\right) \,,
    \label{eq:calpha}
\end{equation}
where the first term contains the one-loop photonic corrections, while the second term accounts
for the emission of soft photons in the region
$\Omega_\text{soft}=\left\{\lambda\le k_0\le\varepsilon\sqrt{s}/2\right\}$, the photon energy
ranging from the fictitious photon mass $\lambda$ , used to regularise infrared divergences,
up to $\varepsilon \sqrt{s}/2$. The eikonal function reads
\begin{equation}
  \mathcal{I}\left(k,\left\{p\right\}\right)=  -\sum_{i,j=1}^4 \mathcal{I}_{ij}\left(k,\left\{p\right\}\right)=- \sum_{i,j=1}^4 \eta_i\eta_j \frac{\left(p_i\cdot p_j\right)}{\left(p_i\cdot k\right)\left(p_j\cdot k\right)}k_0^{2}\,,
  \label{eq:eik}
\end{equation}
where $k$ is the momentum of the real photon with energy $k_0$ and $\eta_i$ represents the
physical charge in positron units flowing into the process from the $i$-th particle.
The one-loop amplitude $\mathcal{M}_V$ includes vertex, self-energy, box and pentagon
corrections in both the $s$- and the $t$-channel, examples of which are shown in
Fig.~\ref{fig:oneloop}. We use the on-shell scheme to deal with ultraviolet (UV) divergences. The infrared (IR) divergences, arising from virtual diagrams in which a photon connects two on-shell electron lines, are regularised with a fictitious mass  of the photon $\lambda$ and cancel against the soft-photon contribution in Eq.~\eqref{eq:calpha}. We checked that $\mathcal{C}_{\alpha}$ is indeed independent of $\lambda$.

The amplitudes were generated using the \textsc{FeynArts}~\cite{Hahn:2000kx,Hahn:2010zi}$\to$\textsc{FeynCalc}~\cite{Shtabovenko:2016sxi,Shtabovenko:2020gxv,Shtabovenko:2023idz} chain and the loop functions are evaluated using the \textsc{Collier}~\cite{Denner:2014gla} library. In order to ensure numerical stability in the most demanding regions of phase space, namely when the photon is emitted collinear to one of the charged legs
or when the final-state electron or positron is scattered at very small angles, we switch to quadruple precision for the whole calculation, using \textsc{LoopTools}~\cite{Hahn:1998yk} for the evaluation of loop functions instead of \textsc{Collier}. As a check, the virtual amplitude was compared with \textsc{Recola}~\cite{Actis:2016mpe} at phase-space point level, finding perfect agreement.
 
The hard contribution in Eq.~\eqref{eq:sigmaNLO} requires the tree-level matrix element
$\mathcal{M}_2$ for $e^+e^-\to e^+e^-\gamma\gamma$, which we compute exactly, including the full
mass dependence, with the \textsc{ALPHA} algorithm~\cite{Caravaglios:1995cd}. The one- and two-photon matrix elements of \textsc{ALPHA}
were checked against an independent in-house implementation, showing perfect consistency.
 
Finally, the integration over the phase space of Eq.~\eqref{eq:phsp} is particularly demanding
for radiative Bhabha scattering, because of the simultaneous presence of the $t$-channel peak at
small scattering angles, which extends down to configurations where one or both fermions are lost
in the beam pipe, and of the soft and collinear peaks associated with emission from each of the
four charged legs. To sample all these structures efficiently, we have developed a new
phase-space parameterisation based on multichannel importance sampling, which allows us to obtain stable
predictions for general event selections, including the single- and no-tagging configurations
of Sec.~\ref{sec:inp-dist-sel}.

\subsection{Matching NLO corrections to multiphoton emission}
\label{subsec:NLOPS}

Going beyond the calculation of radiative Bhabha scattering at NLO requires the inclusion of the contributions due to multiple photon radiation on top of the fixed-order cross section described in the previous Section. Higher-order QED corrections can originate either from unresolved SV contributions or from hard (undetected) bremsstrahlung. In our approach, we include the above corrections according to a PS approach, which is based on the use of the Sudakov form factor to account for unresolved emission to all orders and exact matrix elements for multiple hard radiation.

To match the NLO corrections with the above ingredients and provide predictions at NLOPS accuracy, we use the following master formula
\begin{equation}
    \rmd\sigma_{\rm NLOPS} \, = \,  \sum_{n=1}^\infty \, \Pi(\varepsilon, \{p\}) \,F_{\rm SV} \,
  \frac{1}{n!}\;\left|{\cal M}_{n}\right|^2\;\rmd\Phi_{n}(\{p\},\{k\}) \,. 
  \label{eq:PSMATCH}
\end{equation}
In Eq.~(\ref{eq:PSMATCH}), $\{p\}$ and $\{k\}$ represent the sets of final-state momenta and $\rmd\Phi_{n}(\{p\},\{k\})$ is the exact phase space of the 
$e^+ e^- \to e^+ e^- n \gamma$ process, whose expression is given by Eq.~(\ref{eq:phsp}) in 
Sec.~\ref{subsec:fix-ord}.

The Sudakov form factor $\Pi(\varepsilon, \{p\})$
in Eq.~(\ref{eq:PSMATCH}) is defined as follows
    \begin{equation}
    \Pi (\varepsilon,\{p\} ) \, = \, {\rm exp} \left\{ - \frac{2 \, \alpha}{ \pi} \,\int 
    \rmd \Omega_{k} \, {\cal I}\left(k,\left\{p\right\}\right) \int_0^{1-\varepsilon} \rmd z \, P (z) \right\} \, ,
    \label{eq:SFF}
\end{equation}
and it represents the probability of unresolved QED emission, $i.e.$ of real (soft) photons with energy less than $\varepsilon\sqrt{s}/2$, with $\varepsilon\ll 1$, and virtual photons. The two ingredients entering the Sudakov form factor are the Altarelli-Parisi
unregularised splitting function for the $e \to e +\gamma$ branching~\cite{CZ:1975,Altarelli:1977zs} 
\begin{equation}
    P(z)=\frac{1+z^2}{1-z}\,,
\end{equation}
and the infrared-finite eikonal function ${\cal I}\left(k,\left\{p\right\}\right)$, defined in Eq.~\eqref{eq:eik}. The latter derives from the Yennie--Frautschi--Suura (YFS) exponentiation of soft photon contributions \cite{Yennie:1961ad} and provides the information about the angular distribution of soft and collinear photons. The $\rmd \Omega_k$ integration in Eq.~(\ref{eq:SFF})  of the off-diagonal terms in the YFS factor leads to collinear logarithms, while the diagonal terms yield constant contributions.

Note that, according to Eq.~(\ref{eq:SFF}) and the above ingredients, 
in our approach the resummation of soft and collinear logarithms applies, by construction, to all the gauge-invariant subsets associated with electron and positron radiation, as well as their interference, in both $s$- and $t$-channel dynamics. Actually, the integration of 
${\cal I}\left(k,\left\{p\right\}\right)$ over the photon angular variables gives rise in the ultra-relativistic approximation to a collinear structure of the form $\ln (s / m_e^2 \, \cdot t / u )$. The latter contains angular (interference) contributions and 
effectively reduces to $\ln(|t| /m_e^2)$ in the forward (small-angle) regime, where $|t| \ll s \simeq |u|$ and $t$-channel scattering dominates.

In Eq.~(\ref{eq:PSMATCH}), the contribution of multiple hard photon emission, with energy greater than 
$\varepsilon\sqrt{s}/2$, is encoded in the exact matrix elements ${\cal M}_{n}$, that are computed in our approach using the \textsc{ALPHA} algorithm~\cite{Caravaglios:1995cd}.
In the matrix elements ${\cal M}_{n}$, the running of $\alpha$ is included by
replacing every photon propagator in $s$- and $t$-channel diagrams as
\begin{equation}
    \frac{-i g_{\mu\nu}}{Q^2}\quad\longrightarrow\quad
    \frac{-i g_{\mu\nu}}{Q^2}\cdot \frac{\alpha(Q^2)}{\alpha}\,,
\end{equation}
where $\alpha(Q^2)$ is the Dyson-resummed electromagnetic coupling and $\alpha =\alpha (0)$.

It is worth noticing that, since photon emission beyond NLO is described in
terms of exact matrix elements, we do not need any specific prescription to map
the $n$-photon kinematics onto configurations with fewer photons\footnote{A
mapping is still needed to evaluate $F_{\rm SV}$ in Eq.~\eqref{eq:fsv}, as
discussed in the following.}. A mapping of the external momenta, as adopted in
Ref.~\cite{Budassi:2026lmr}, could give rise to spurious enhancements in
radiative Bhabha scattering, because of the interplay between $s$- and
$t$-channel dynamics and the critical dependence of
the matrix element from the kinematics in the very forward region.

In the calculation of the observables according to Eq.~(\ref{eq:PSMATCH}), the dependence of the soft-hard photon separator $\varepsilon$ cancels between the Sudakov form factor and the integration of hard-bremsstrahlung matrix elements in the energy region above $\varepsilon$.

Finally, the factor $F_{\rm SV}$ in Eq.~(\ref{eq:PSMATCH}) ensures that the
matched cross section reproduces the exact NLO SV correction of
Eq.~(\ref{eq:calpha}). At ${\cal O}(\alpha)$, the Sudakov form factor only
provides the LL part of this correction, $\mathcal{C}_{\alpha}^{\rm LL}$, which
is by definition the argument of the exponential of Eq.~(\ref{eq:SFF}). The missing part is
recovered by defining
\begin{equation}
    F_{\rm SV}=1+\left(\mathcal{C}_{\alpha}-\mathcal{C}_{\alpha}^{\rm LL}\right)\,,
    \label{eq:fsv}
\end{equation}
so that the product $\Pi(\varepsilon,\{p\})\,F_{\rm SV}$ reproduces
$1+\mathcal{C}_\alpha$ at ${\cal O}(\alpha)$ in the one-photon sample.

Since $\mathcal{C}_\alpha$ and $\mathcal{C}_\alpha^{\rm LL}$ are defined on
single-photon kinematics, for events with $n\ge 2$, Eq.~(\ref{eq:fsv}) is evaluated by preserving the momentum of one photon
$\bar{k}$ and clustering the remaining ones. This leaves an ambiguity in the choice
of $\bar{k}$, which can be addressed by considering the soft-factorisation theorem in QED. Indeed, in the soft-limit, the virtual correction to a radiative process factorises into a universal eikonal factor times the virtual correction to the process with one
photon less~\cite{Yennie:1961ad,Weinberg:1995mt,Engel:2021ccn}
\begin{equation}
\label{eq:LBK}
    \Re\{\mathcal{M}_{n}^{V}\mathcal{M}_{n}^{\dagger}\}
    = 4\pi\alpha\,\frac{\mathcal{I}(k,\{p\})}{k_0^2}\,
    \Re\{\mathcal{M}_{n-1}^{V}\mathcal{M}_{n-1}^{\dagger}\}\,,
\end{equation}
where $k$ is the momentum of the soft photon. The preserved photon should therefore be the most distant one, according to a
suitable soft-safe definition of distance, while the other photons are removed
by the mapping. We decide to select
$\bar{k}$ by means of a CKKW-like measure~\cite{Catani:2001cc}. For each photon $k_i$ we define
\begin{equation}
    d(k_i)=\min_{j}\,\left\{ \min\{k_{0,i}^2,\,p_{0,j}^2\}\,(1-\cos\theta_{ij}) \right\},
\end{equation}
where $j$ runs over the charged legs and $\theta_{ij}$ is the angle between
$\vec{k}_i$ and $\vec{p}_j$, and we preserve the photon $\bar{k}$ that satisfies
the condition
\begin{equation}
    d(\bar{k})\ge d(k_i)\quad \forall i=1,\dots,n\,,
\end{equation}
$i.e.$ the most distant. This prescription is soft and collinear safe, since
$d(k_i)\to 0$ for photons that become soft or collinear to any charged leg. As
a consequence, such photons are never selected as $\bar{k}$ and are always
absorbed by the mapping, so that in the soft limit $F_{\rm SV}$ is evaluated on
the kinematics of the process without them, consistently with the
factorisation of Eq.~(\ref{eq:LBK}). The mapping onto single-photon kinematics follows the procedure detailed in
Tab.~5 of Ref.~\cite{Budassi:2026lmr}.

Note that in Ref.~\cite{Budassi:2026lmr}, for the $s$-channel processes
$e^+e^-\to X^+X^-\gamma$, the preserved photon was the {\it hardest} one. The
two prescriptions coincide in the limit where the mapped photons become soft,
since in this case the hardest photon is also the most resolved one, and both
reproduce the factorisation of Eq.~(\ref{eq:LBK}). They differ only for
configurations with more than one hard photon, $i.e.$ beyond the accuracy of our
NLOPS formulation. For radiative Bhabha scattering, however, the choice of the
hardest photon is not adequate in practice. Because of the dominance of
$t$-channel and collinear configurations, the hardest photon is frequently
emitted close to the beam direction, and preserving its momentum can map the
event onto a single-photon configuration in which all the final-state particles
are scattered at very small angles and lost in the beam pipe, which is not
representative of the event under consideration. We have also checked that, for $e^+e^-\to\mu^+\mu^-\gamma$ and $e^+e^-\to\pi^+\pi^-\gamma$, the CKKW-like choice leads to differences beyond the accuracy of our NLOPS formulation for any observable where the virtual correction to two-photon emission represents an $\mathcal{O}(\alpha^2)$ effect, which are therefore part of its intrinsic theoretical uncertainty.

Finally, let us note that the structure of Eq.~(\ref{eq:PSMATCH}) is exact at
${\cal O}(\alpha)$ and resums the LL contributions of the form $\alpha^n L^n$ to all orders, $L$ being
the relevant collinear logarithm. Therefore, the first terms approximately included in our
formulation are of ${\cal O}(\alpha^2 L)$, whose typical size at flavour factories is at the level of $0.1\%$ relative to the Born process. We take this as an
estimate of the theoretical uncertainty of our predictions. For observables that
require two or more resolved photons, the accuracy is instead LO with LL resummation.

\section{Numerical results}
\label{sec:numerical-results}
In the present Section, we show and discuss the numerical results as obtained by
the implementation of radiative Bhabha scattering in the latest version of
\textsc{BabaYaga@NLO}, using the following set of input parameters
\begin{align*}
    \alpha & = 1/137.03599908\,,\\
    m_e    & = 0.51099895~\,\text{MeV}\, ,
\end{align*}
and switching off vacuum polarisation effects, in order to focus on the pure QED radiative corrections. Since electroweak contributions are presently neglected in our calculation, we focus on c.m. energies reachable by low-energy $e^+ e^-$ colliders.

First, we present in Sec.~\ref{sec:validation} tuned
comparisons with the predictions of the MC code \textsc{McMule} at the level of
NLO corrections, for two of the experimental scenarios defined
in~\cite{Aliberti:2024fpq}. In the same Section, we show a sample of exclusive observables for the high-multiplicity final state $e^+ e^- \gamma \gamma \gamma$, to highlight the potential of the code in the description of hard multiphoton dynamics.    

In Sec.~\ref{sec:subsec-numerical}, we present our best predictions for various observables at NLOPS accuracy, considering both tagged and untagged configurations. For the latter, we adopt the same set of input parameters, and we make use of the event selection criteria detailed in Sec.~\ref{sec:inp-dist-sel}, in order to consider the different signatures where radiative Bhabha scattering plays a role as a prominent background.

\subsection{Event selections and distributions}
\label{sec:inp-dist-sel}

As remarked in the Introduction, at flavour factories radiative Bhabha scattering is a background to a broad spectrum of measurements. The latter
differ in the number of charged tracks that define the signal process and can
be classified accordingly. To cover a representative set of the experimental
situations of interest, we first define the conditions under which the $e^\pm$
particles and the photons are considered tagged, $i.e.$ detected. They are given
in Tab.~\ref{tab:scenarios} for a BES~III-like and a Belle~II-like scenario at
$\sqrt{s} = 4$~GeV and $\sqrt{s} = 10$~GeV, respectively. Of course, our definition is an oversimplification of real experimental selection requirements, but we believe it captures the most challenging phase space regions.

\begin{table}[htbp]
\centering
\renewcommand{\arraystretch}{1.5}
\small
\begin{tabular}{p{7cm} p{7cm}}
\bottomrule
\textbf{BES~III} &
\textbf{Belle~II } \\
\midrule
\makecell[l]{
$|\cos\theta^{\pm}| \le 0.93 
$\\[4pt]
$\left( |\cos\theta_\gamma| \le 0.8 \ \ {\rm or}\ \ 0.86 < |\cos\theta_\gamma| < 0.92 \right)$ \\
${\rm and}\ \ E_\gamma \ge 400~\mathrm{MeV}$}
&
\makecell[l]{
$0.65~\mathrm{rad} \le \theta^{\pm} \le 2.75~\mathrm{rad}$\\[4pt]
$0.6~\mathrm{rad} \le \theta_\gamma \le 2.7~\mathrm{rad} \,\, \, {\rm and} \, \, \, E_\gamma \ge 1.5~\mathrm{GeV}$
}
\\
\bottomrule
\end{tabular}
\caption{Tagging conditions used for the simulation of radiative Bhabha
scattering according to a BES~III-like and a Belle~II-like scenario at
$\sqrt{s} = 4$~GeV and $\sqrt{s} = 10$~GeV, respectively. A charged particle
(photon) is considered tagged, $i.e.$ detected, if it satisfies the conditions
on $\theta^\pm$ ($\theta_\gamma$ and $E_\gamma$), and untagged otherwise. The variables $\theta^\pm$ denote the scattering angles of the charged particles,
while $\theta_\gamma$ and $E_\gamma$ are the photon angle and energy.}
\label{tab:scenarios}
\end{table}

Based on these tagging conditions, we simulate radiative Bhabha scattering according to the three following signatures:
\begin{itemize}

\item[1.] {\bf Double tagging}.  
For such situation, we require that electron and positron are both detected within the acceptance cuts given in Tab.~\ref{tab:scenarios}, along with at least one photon that is required to satisfy the conditions as in  Tab.~\ref{tab:scenarios}. This configuration, where all final-state particles are explicitly reconstructed, is relevant for measurement of the pion form factor, luminosity monitoring and search for a dark photon $A^{\prime}$ in the process $e^+ e^- \to A^{\prime} \gamma \to e^+ e^-\gamma$.

\item[2.] {\bf Single tagging}. In this case, we require that at least one photon is observed according to the cuts of Tab.~\ref{tab:scenarios} and at least one charged track satisfies the detection conditions again given in Tab.~\ref{tab:scenarios}. This event selection, where one of the charged particles may escape detection, is of interest for the inclusive measurement of the $R$ ratio with the method of ISR, where radiative Bhabha scattering is the dominant background.

\item[3.] {\bf No tagging}.  
In this configuration, we simply require that the signature is given by at least one detected photon according to the criteria of Tab.~\ref{tab:scenarios} but the signal events do not contain any charged tracks. This event selection, where both fermions escape detection and are not tagged, is applied in the radiative return search for dark particles decaying into an invisible final state.

\end{itemize}
For double tagging, the observable of main interest is the invariant mass distribution of the $e^+ e^-$ pair. For single tagging and no tagging, the relevant experimental quantity is the energy spectrum of the hardest observed photon $E_{\gamma^{(h)}}$.

\subsection{Validation}
\label{sec:validation}
For the validation of the new version of the \textsc{BabaYaga@NLO} generator,
we do not use the tagging conditions of Tab.~\ref{tab:scenarios}. Instead, we
adopt two of the scenarios defined in~\cite{Aliberti:2024fpq} and summarised in Tab.~\ref{tab:rmcl2}, which we denote
RMCL2 - BES~III and RMCL2 - B to distinguish them from the BES~III and
Belle~II setups introduced above. For these scenarios, independent NLO
predictions from \textsc{McMule} are publicly available~\cite{Aliberti:2024fpq},
allowing for a direct tuned comparison\footnote{At LO, we also checked the integrated cross section in a single-tag
configuration against \textsc{RABHAT}~\cite{Tobimatsu:1989yv} and
\textsc{TEEGG}~\cite{Karlen:1987vk}, finding agreement with \textsc{RABHAT} well
below the per-mille level. This comparison revealed an inconsistency in the
event weight of \textsc{TEEGG}, confirmed by its author~\cite{Karlen:private},
which leads to an underestimate of the cross section. Once corrected,
\textsc{TEEGG} agrees with the other calculations.}.
\begin{table}[htbp]
\centering
\renewcommand{\arraystretch}{1.5}
\small
\begin{tabular}{p{7cm} p{7cm}}
\bottomrule
\textbf{RMCL2 - BES~III} &
\textbf{RMCL2 - B} \\
\midrule
\makecell[l]{
$|\cos\theta^{\pm}| < 0.93 \ \ {\rm and}\ \ p_\perp^{\pm} > 300~\mathrm{MeV}$\\[4pt]
$\left( |\cos\theta_\gamma| < 0.8 \ \ {\rm and}\ \ E_\gamma > 25~\mathrm{MeV} \right)$ \ \ {\rm or} \\
$\left( 0.86 < |\cos\theta_\gamma| < 0.92 \ \ {\rm and}\ \ E_\gamma > 50~\mathrm{MeV} \right)$ \\[4pt]
exactly one photon with $E_\gamma \ge 400~\mathrm{MeV}$}
&
\makecell[l]{
$0.65~\mathrm{rad} \le \theta^{\pm} \le 2.75~\mathrm{rad} \,\, \, {\rm and} \, \, \, p_{\pm} > 1~\mathrm{GeV}$\\[4pt]
$0.6~\mathrm{rad} \le \theta_\gamma \le 2.7~\mathrm{rad} \,\, \, {\rm and} \, \, \, E_\gamma > 3~\mathrm{GeV}$\\[4pt]
$\theta_{\gamma^{(h)},\tilde\gamma} < 0.3~\mathrm{rad} \,\, \, {\rm and} \, \, \, M_{ee\gamma} > 8~\mathrm{GeV}$\\[4pt]
$M_{ee} > 0.3~\mathrm{GeV}$
}
\\
\bottomrule
\end{tabular}
\caption{Event selections of the RMCL2 - BES~III and RMCL2 - B scenarios of~\cite{Aliberti:2024fpq}, at $\sqrt{s} = 4$~GeV and $\sqrt{s} = 10$~GeV,
respectively. The variables $\theta^\pm$, $p_{\pm} = |\vec p_\pm|$ and
$p_\perp^\pm$ denote the scattering angles, momenta and transverse momenta of
the charged particles, while $\theta_\gamma$ and $E_\gamma$ are the photon
angle and energy. $\gamma^{(h)}$ is the hardest photon satisfying the photon
cuts, $M_{ee} = \sqrt{(p_+ + p_-)^2}$ and
$M_{ee\gamma} = \sqrt{(p_+ + p_- + p_{\gamma^{(h)}})^2}$.
$\theta_{\gamma^{(h)},\tilde\gamma}$ is the angle between
$\vec p_{\gamma^{(h)}}$ and $\vec p_{\tilde\gamma} = -(\vec p_+ + \vec p_-)$.}
\label{tab:rmcl2}
\end{table}

\begin{figure}[t]
  \centering
  \includegraphics[width=\textwidth]{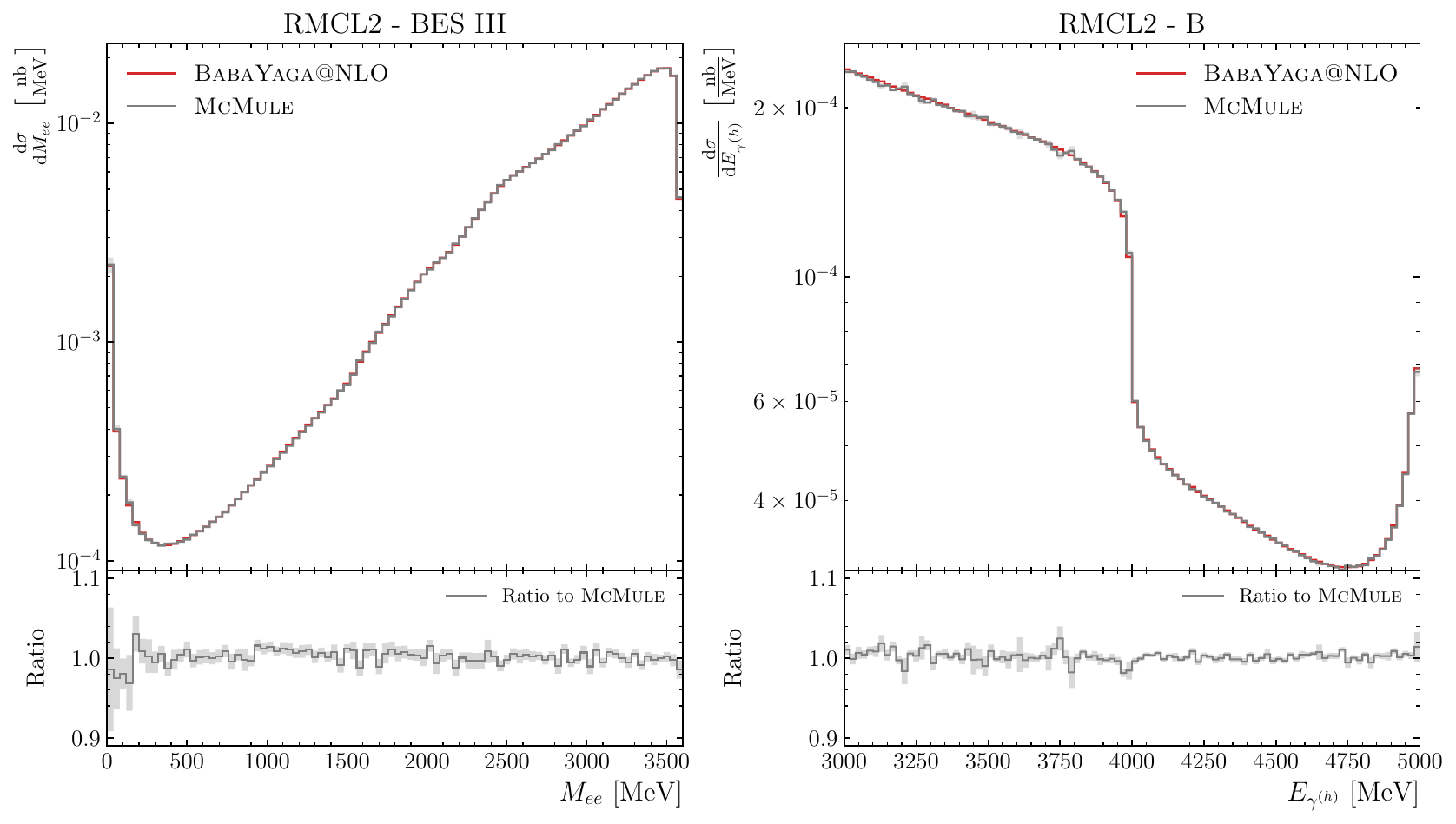}
  \caption{Comparison between \textsc{BabaYaga@NLO} and
    \textsc{McMule} at NLO for the
    RMCL2 - BES~III (left) and RMCL2 - B (right) scenarios of
    Tab.~\ref{tab:rmcl2}. Left panel: invariant mass distribution of the
    $e^+e^-$ pair. Right panel: energy spectrum of the hardest photon within the acceptance. The lower panels show the ratio to \textsc{McMule}, the shaded band indicates
    the statistical uncertainty.}
  \label{fig:confronto_mxx}
\end{figure}

In Fig.~\ref{fig:confronto_mxx} we compare the predictions of
\textsc{BabaYaga@NLO}, run with the new phase-space parameterisation, with those
of \textsc{McMule}. Both calculations are performed at NLO accuracy and
without any vacuum polarisation effect, so that the comparison includes only photonic radiative corrections and checks the new phase-space implementation.
For the RMCL2 - BES~III scenario (left panel) we show the invariant
mass distribution of the $e^+e^-$ pair, $\mathrm{d}\sigma/\mathrm{d}M_{ee}$,
while for the RMCL2 - B scenario (right panel) we show the energy
spectrum of the hardest photon within the acceptance, $\mathrm{d}\sigma/\mathrm{d}E_{\gamma^{(h)}}$.

The ratios to \textsc{McMule}, shown in the lower panels, are compatible
with unity within the statistical uncertainties and show no systematic
trend. These uncertainties are dominated by the \textsc{McMule} samples,
the statistical error of the \textsc{BabaYaga@NLO} predictions being
negligible in the comparison. The largest fluctuations, at the level of a few
per cent, occur in the RMCL2 - BES~III scenario at low $M_{ee}$, where
the cross section is smaller, while for the RMCL2 - B scenario the
agreement is at the per-cent level or better over the full spectrum.

The comparison with \textsc{McMule} probes the region where at most two
photons are resolved. Beyond this region, \textsc{BabaYaga@NLO} generates the exact kinematics of events with an arbitrary number
of photons. As already remarked, for radiative Bhabha
scattering, these events are computed with the exact $n$-photon
tree-level matrix elements, computed with \textsc{ALPHA}~\cite{Caravaglios:1995cd}. Here we make this explicit by considering the process
$e^+e^-\to e^+e^-\gamma\gamma\gamma$ at LO, with \emph{exactly} three
photons in the final state. We consider observables sensitive to the transverse momentum and to the energy of each of the three photons, including the region of large-angle emission where approaches based on collinear approximations, such as structure functions, are not applicable or only approximate. Since
three resolved photons are required, these observables are also beyond
the reach of an NLO calculation of $e^+e^-\to e^+e^-\gamma$.

We adopt the event selection of the RMCL2 - BESIII scenario and
additionally require the other two photons to satisfy the same energy
and angular cuts. As in the original selection, exactly one photon with
energy above $400$~MeV is required within the acceptance. The photons
are ordered in energy, $E_{\gamma,1} > E_{\gamma,2} > E_{\gamma,3}$, and
for each of them we consider the transverse momentum with respect to the
closest final-state lepton,
\begin{equation}
  p_{\perp,i} = \min_{\ell=e^+,e^-} \, |\vec{k}_i| \sin\theta_{i\ell} ,
\end{equation}
where $\theta_{i\ell}$ is the angle between photon $i$ and lepton $\ell$.
We also consider the invariant mass $M_{ee\gamma\gamma}$ of the
$e^+e^-$ pair and the two most energetic photons.

\begin{figure}[t]
  \centering
  \includegraphics[width=\textwidth]{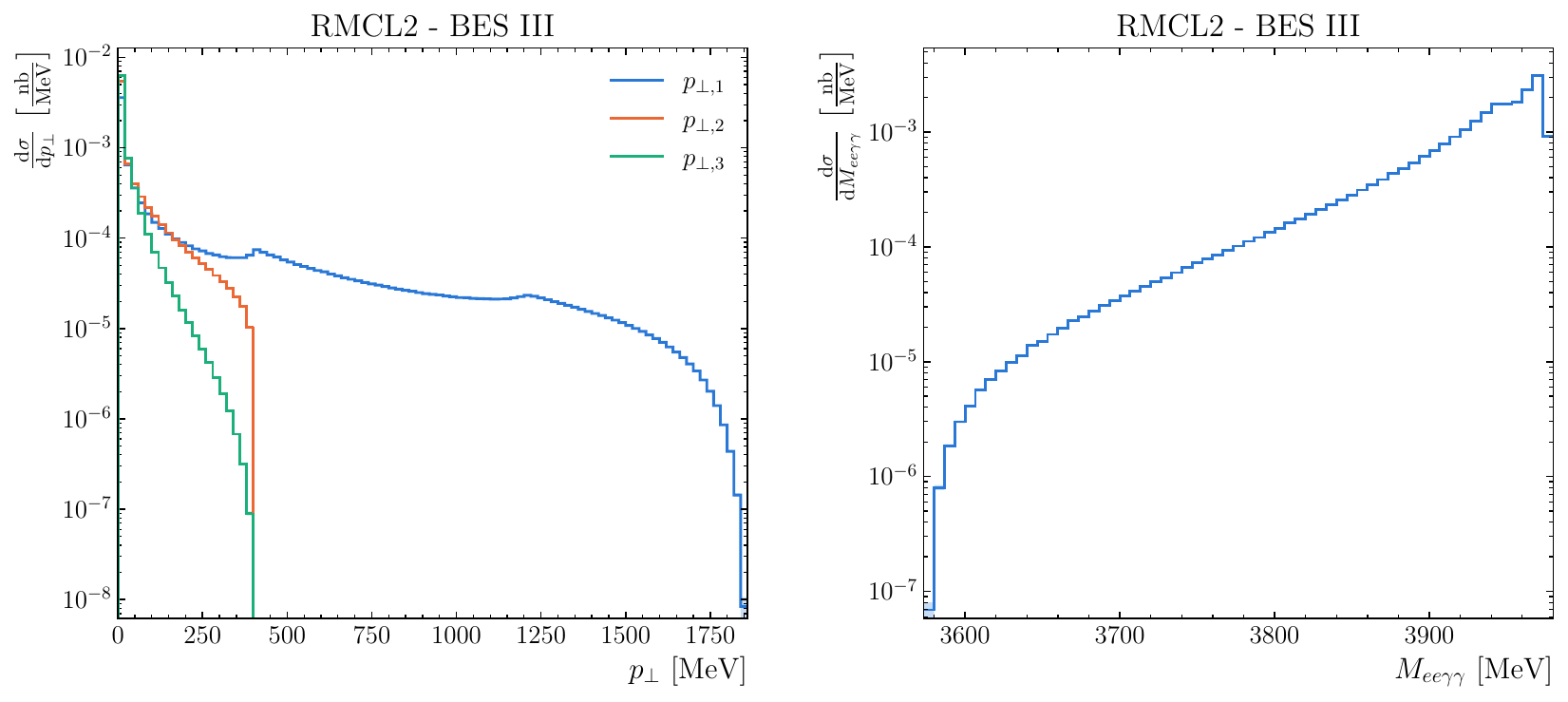}
  \caption{LO predictions for
    $e^+e^-\to e^+e^-\gamma\gamma\gamma$ with exactly three photons in
    the RMCL2 - BESIII scenario, with the two additional photons
    required to pass the energy and angular cuts, computed with
    \textsc{BabaYaga@NLO} using the exact three-photon tree-level matrix
    element from \textsc{ALPHA}. Left panel:
    transverse momentum of the energy-ordered photons with respect to
    the closest final-state lepton. Right panel: invariant mass of the
    $e^+e^-$ pair and of the two most energetic photons.}
  \label{fig:plot_3g}
\end{figure}

The distributions are shown in Fig.~\ref{fig:plot_3g}. In the
$p_\perp$ spectra (left panel) all three photons show a pronounced peak
at small $p_\perp$, corresponding to emission collinear to the
final-state leptons, which is the only region a collinear approach can
populate. The spectra of the second and third photons are
sharply cut at $p_{\perp} = 400$~MeV, as a consequence of the requirement
of a single photon above $400$~MeV within the acceptance, which forces
their energy, and hence their transverse momentum, below this value.

The $M_{ee\gamma\gamma}$ distribution (right panel) probes the energy spectrum of the least energetic photon as in the c.m. frame the following relation holds
\begin{equation}
  M_{ee\gamma\gamma}^2 = s - 2\sqrt{s}\,E_{\gamma,3} .
\end{equation}
The distribution therefore maps the energy spectrum of the softest
photon, its lower edge corresponds to $E_{\gamma,3} = 400$~MeV, and it
rises towards the upper edge, where the third photon is soft, up to the
threshold set by the energy cut.

\subsection{Predictions at NLOPS accuracy}
\label{sec:subsec-numerical}

In this Section, we present the numerical results at NLOPS accuracy obtained with the new
version of \textsc{BabaYaga@NLO} according to realistic event selection criteria, as given
by the BES\,III and Belle\,II scenarios of Tab.~\ref{tab:scenarios} and by the
three signatures (double, single and no tagging) described in Sec.~\ref{sec:inp-dist-sel}.
The relative contributions shown in the plots and due to NLO and higher-order multiphoton
corrections are defined as follows:
\begin{align}
  K_{\rm NLO} &= \frac{{\rm d}\sigma_{\rm NLO}-{\rm d}\sigma_{\rm LO}}{{\rm d}\sigma_{\rm LO}}\,,
  \label{eq:knlo}\\
  K_{\rm HO}  &= \frac{{\rm d}\sigma_{\rm NLOPS}-{\rm d}\sigma_{\rm NLO}}{{\rm d}\sigma_{\rm LO}}\,,
  \label{eq:kho}
\end{align}
where ${\rm d}\sigma$ is a short-hand notation that stands for the differential cross section
as a function of the observable under consideration, $i.e.$ the invariant mass $M_{ee}$ of the
$e^+e^-$ pair for double tagging and the energy $E_{\gamma^{(h)}}$ of the hardest photon
within the acceptance for single and no tagging.

Before discussing the differential observables, we report in
Tab.~\ref{tab:xsec} the integrated cross sections at LO, NLO and NLOPS accuracy
for the three signatures and the two scenarios. As can be seen, the single tagging configuration has the largest cross section at a given c.m. energy, while the double tagging and no tagging event selection display similar cross section values. For double and single tagging, the NLO corrections are of the order of a few per-cent, while higher-order effects amount to a few per-mille or below it. For the no tagging configuration, the NLO corrections are below one per-cent, while QED resummation contributes at the one per-mille level.
\begin{table}[t]
\centering
\renewcommand{\arraystretch}{1.2}
\begin{tabular}{llccc}
\toprule
Scenario & Signature & $\sigma_{\rm LO}$ (nb) & $\sigma_{\rm NLO}$ (nb) & $\sigma_{\rm NLOPS}$ (nb) \\
\midrule
\multirow{3}{*}{BES\,III}
 & double tagging & 18.95 & 18.02 & 18.03 \\
 & single tagging & 31.01 & 31.89 & 31.77 \\
 & no tagging     & 17.38 & 17.43 & 17.40 \\
\midrule
\multirow{3}{*}{Belle\,II}
 & double tagging & 1.075 & 1.048 & 1.044 \\
 & single tagging & 3.173 & 3.200 & 3.185 \\
 & no tagging     & 1.166 & 1.149 & 1.146 \\
\bottomrule
\end{tabular}
\caption{Integrated cross sections in nb at LO, NLO and NLOPS accuracy for
radiative Bhabha scattering, for the three signatures of
Sec.~\ref{sec:inp-dist-sel} in the BES\,III and Belle\,II scenarios of
Tab.~\ref{tab:scenarios}. The MC statistical uncertainty is not shown, as it is
below the quoted digits.}
\label{tab:xsec}
\end{table}

\begin{figure}[t]
  \centering
  \includegraphics[width=\textwidth]{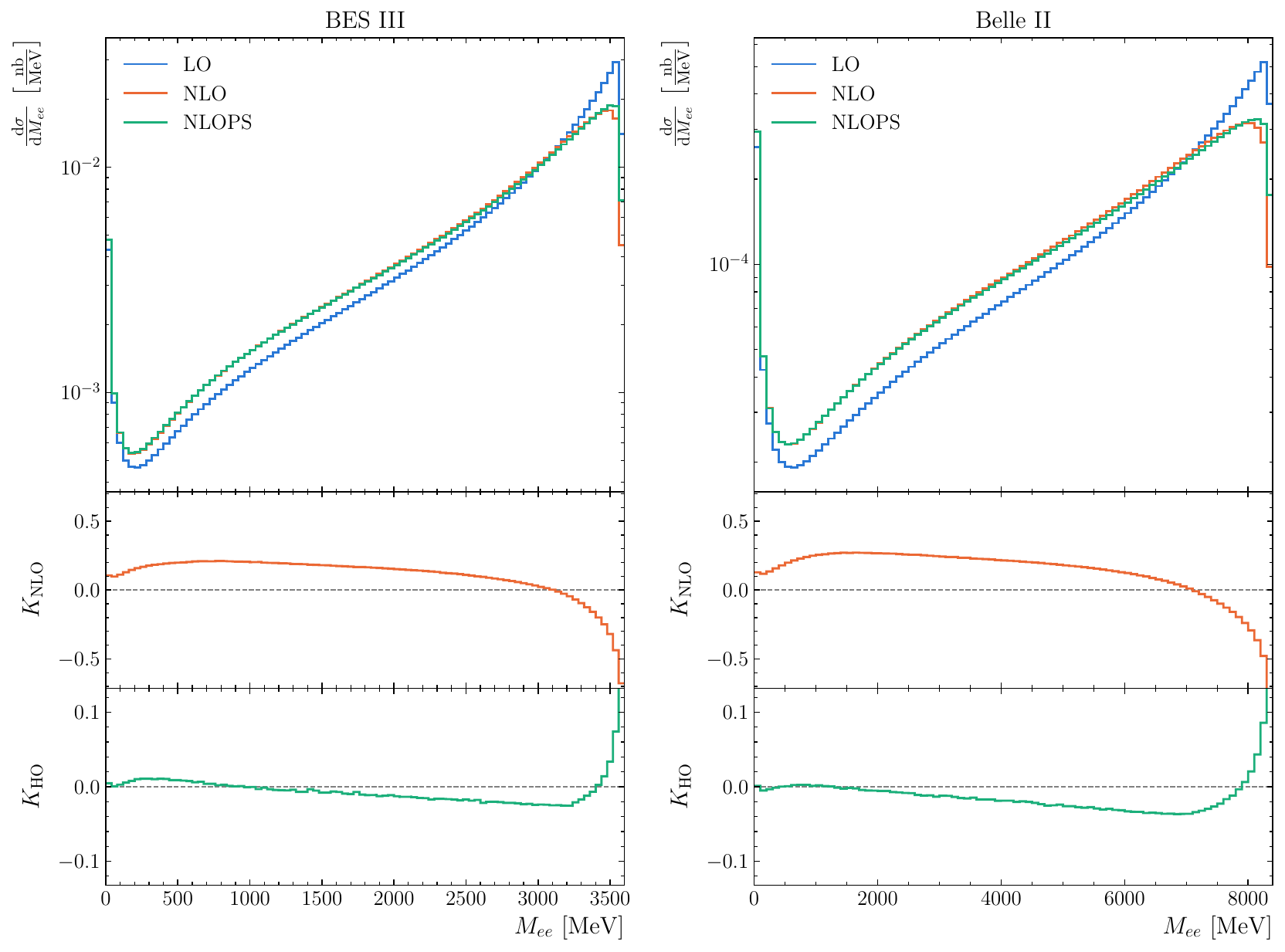}
  \caption{Invariant mass distribution of the $e^+e^-$ pair for double tagging, in the
   BES\,III (left) and Belle\,II (right) scenarios of Tab.~\ref{tab:scenarios}.
    Upper panels: differential cross section at LO, NLO and NLOPS accuracy. Middle and lower
    panels: relative NLO and higher-order corrections $K_{\rm NLO}$ and $K_{\rm HO}$, as
    defined in Eqs.~(\ref{eq:knlo}) and (\ref{eq:kho}).}
  \label{fig:nlops_dt}
\end{figure}

In Fig.~\ref{fig:nlops_dt} we show the $M_{ee}$ distribution for double
tagging. In both scenarios, the NLO corrections are positive and sizeable
over most of the spectrum. The $K_{\rm NLO}$ contribution grows from about $+11\%$
($+13\%$) in the lowest bin to a maximum of about $+21\%$ ($+27\%$)
around $M_{ee}\simeq 0.8$~GeV ($1.6$~GeV) for the BES\,III
(Belle\,II) setup, and then decreases smoothly with increasing
$M_{ee}$, changing sign around $M_{ee}\simeq 3.1$~GeV ($7$~GeV). Towards the
upper edge of the distribution, where the tagged photon is forced close
to its lowest allowed energy and the phase space for additional real
radiation shrinks, the NLO correction becomes large and negative,
reaching about $-70\%$ in the last bin. In the same region, the
higher-order corrections change sign and grow rapidly, up to about
$+20\%$ in the last bin, partially compensating the NLO contribution, as
expected from the exponentiation of soft-photon effects. Over the rest of
the spectrum, $K_{\rm HO}$ is at the level of a few per cent. It ranges
from about $+1\%$ at low $M_{ee}$ to about $-2.5\%$ around $3$~GeV for
BES\,III, and from a few per mille at low $M_{ee}$ to about $-3.5\%$
around $7$~GeV for Belle\,II, with a smooth transition to the high
invariant-mass region.

\begin{figure}[t]
  \centering
  \includegraphics[width=\textwidth]{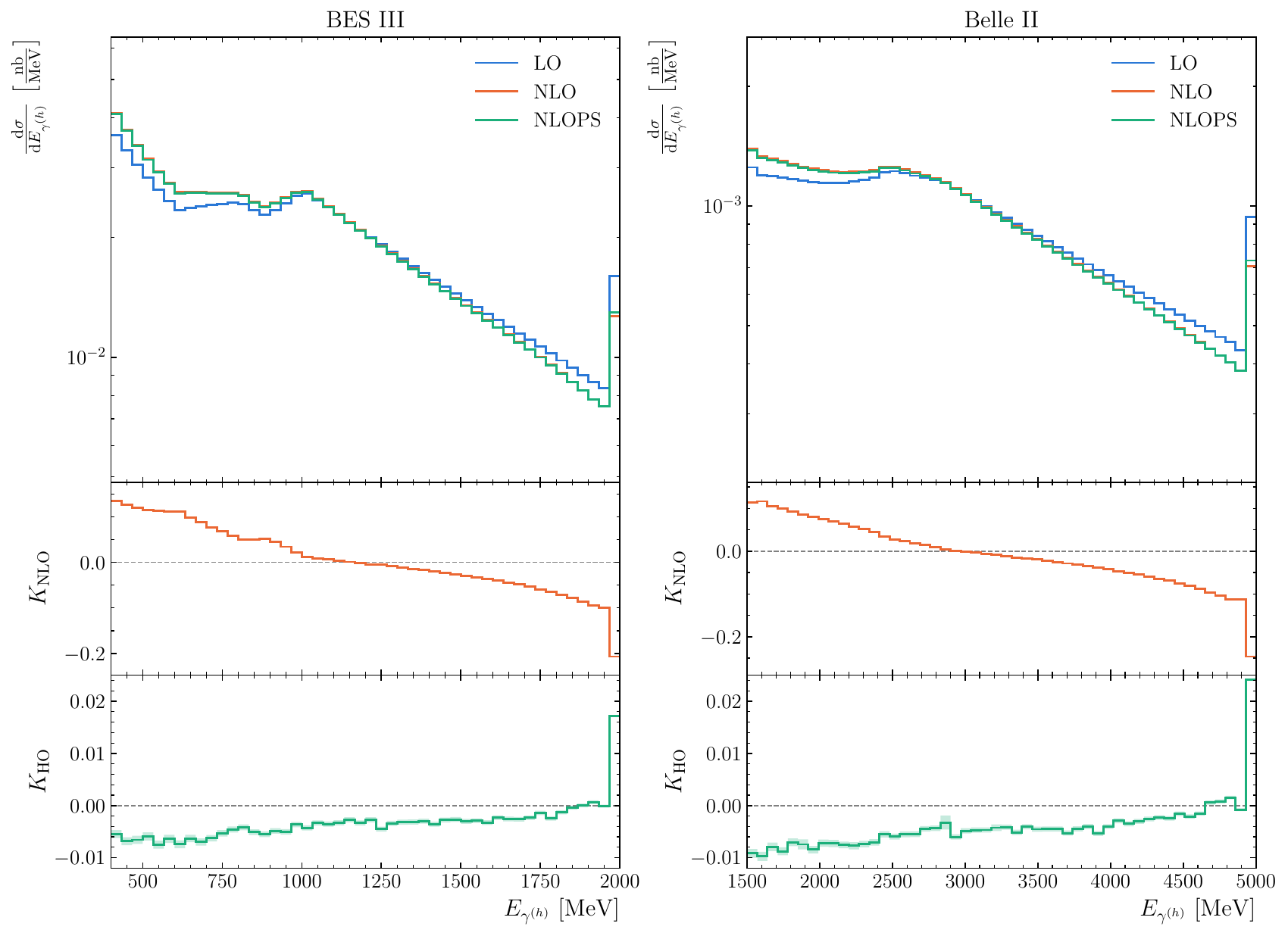}
  \caption{Energy spectrum of the hardest photon within the acceptance for single tagging,
    in the BES\,III (left) and Belle\,II (right) scenarios. Panels and
    $K_{\rm NLO}$, $K_{\rm HO}$ as in Fig.~\ref{fig:nlops_dt}, with the definitions of
    Eqs.~(\ref{eq:knlo}) and (\ref{eq:kho}).}
  \label{fig:nlops_st}
\end{figure}

Figure~\ref{fig:nlops_st} shows the energy spectrum of the hardest photon
for single tagging. The NLO corrections are positive at the lower end of
the spectrum, about $+13\%$ ($+11\%$) at $E_{\gamma^{(h)}}=0.4$~GeV
($1.5$~GeV) for the BES\,III (Belle\,II) setup, and decrease smoothly
with increasing photon energy. They reach about $-10\%$ towards the
upper end of the spectrum and about $-21\%$ ($-25\%$) in the last bin.
For $E_{\gamma^{(h)}}\to\sqrt{s}/2$, the reduced invariant mass
$s^{\prime}=s-2\sqrt{s}\,E_{\gamma^{(h)}}$ tends to zero and the spectrum
probes the region of the Coulomb peak, which is responsible for the rise
of the LO cross section in the last bin. Since the observed photon
carries almost all the available energy, the phase space for additional
real radiation is restricted and the negative virtual plus soft-photon
corrections dominate. The higher-order corrections follow the same
pattern in the two scenarios. At low and intermediate photon energies,
$K_{\rm HO}$ is negative and below one per cent in absolute value. As
$E_{\gamma^{(h)}}$ increases, where soft-photon effects become dominant,
$K_{\rm HO}$ tends to zero and then turns positive, reaching about $+2\%$
in the last bin. The exponentiation of soft-photon contributions thus
partially compensates the large negative NLO corrections in the region
where they are largest.

\begin{figure}[t]
  \centering
  \includegraphics[width=\textwidth]{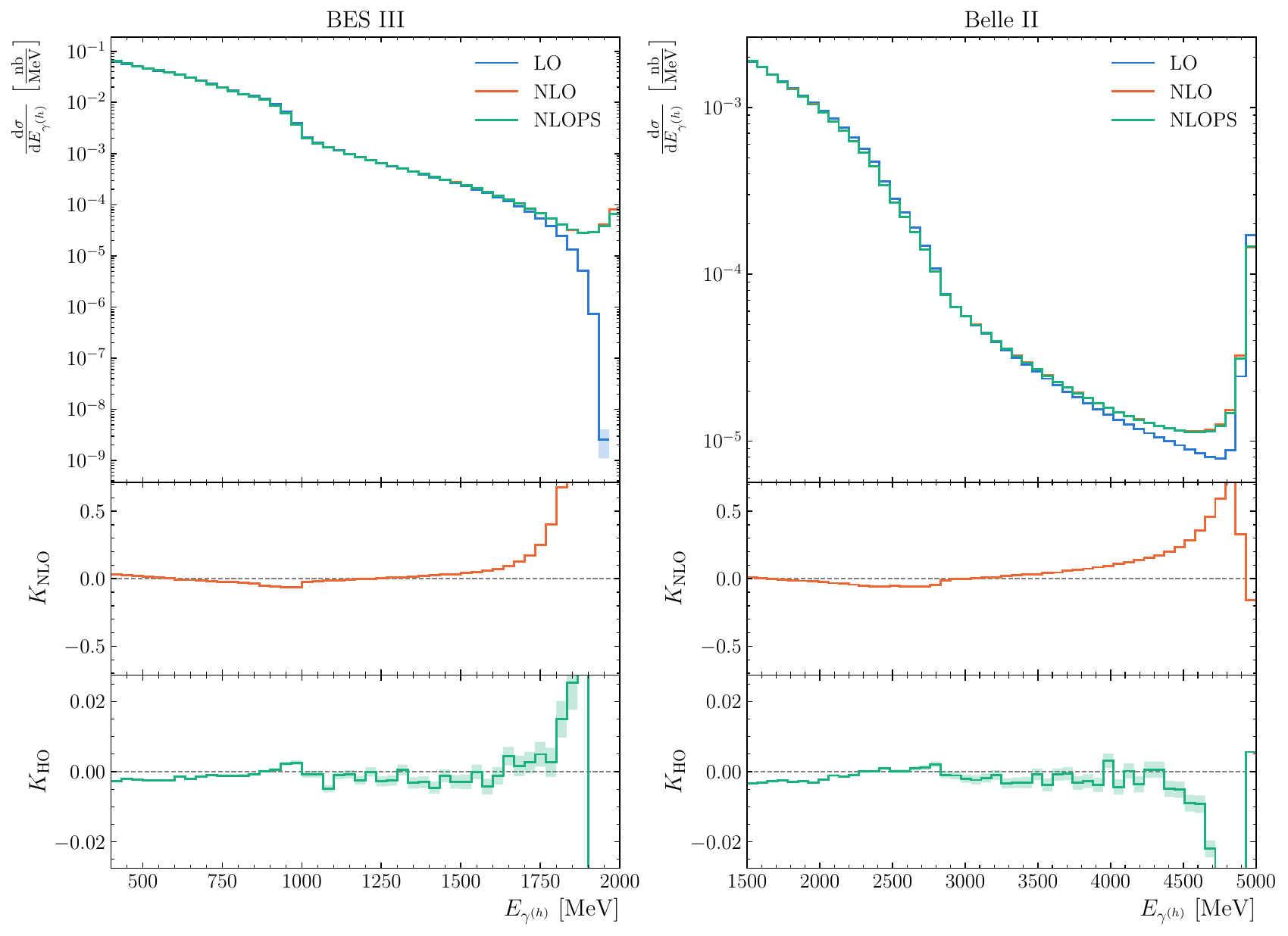}
  \caption{Energy spectrum of the hardest photon within the acceptance for no tagging, in
    the BES\,III (left) and Belle\,II (right) scenarios. Panels and
    $K_{\rm NLO}$, $K_{\rm HO}$ as in Fig.~\ref{fig:nlops_dt}, with the definitions of
    Eqs.~(\ref{eq:knlo}) and (\ref{eq:kho}).}
  \label{fig:nlops_nt}
\end{figure}

The same observable for no tagging is shown in Fig.~\ref{fig:nlops_nt}.
In this case, the kinematics differs substantially from single and double
tagging. At LO the transverse momentum of the detected photon must be
balanced by the two undetected leptons, which, being confined close to
the beam axis outside the acceptance, can only carry a limited amount of
transverse momentum. As the photon energy increases, the leptons are
forced towards larger angles, where the $t$-channel contribution is
suppressed, and the LO cross section falls steeply. In the BES\,III
scenario, the configuration eventually becomes kinematically forbidden,
and the LO spectrum vanishes at $E_{\gamma^{(h)}}\simeq 1.94$~GeV. In the
Belle\,II  scenario, the wider forward region outside the acceptance
allows the leptons to carry a larger transverse momentum, and no such
limit occurs below the beam energy. Beyond LO, additional real radiation
can contribute to balancing the transverse momentum of the observed
photon, thus populating regions that are suppressed or forbidden at LO.

In both scenarios, the NLO corrections are small at the lower end of the
spectrum, about $+3\%$ ($+1\%$) for the BES\,III (Belle\,II) setup,
become negative with increasing photon energy, reaching about $-6\%$, and then change sign again
at $E_{\gamma^{(h)}}\simeq 1.2$~GeV ($3$~GeV). Towards the upper end of
the spectrum, where the LO cross section is strongly suppressed,
$K_{\rm NLO}$ grows rapidly. For BES\,III it exceeds $+100\%$ close to
the kinematic endpoint, beyond which only the NLO and NLOPS predictions
are non-vanishing, while for Belle\,II it reaches about $+75\%$ around
$4.8$~GeV and decreases to about $+30\%$ and $-16\%$ in the last two
bins, where the LO spectrum rises again in correspondence of the Coulomb
peak. The higher-order corrections are at the level of a few per mille over
most of the spectrum and become relevant only where the LO cross section
is suppressed, reaching about $-7\%$ around $4.8$~GeV for Belle\,II.
For BES\,III, close to and beyond the endpoint the NLO prediction
effectively becomes the leading-order one, and the normalisation to
${\rm d}\sigma_{\rm LO}$ is no longer meaningful. In this region the size
of the higher-order corrections is better estimated by
$({\rm d}\sigma_{\rm NLOPS}-{\rm d}\sigma_{\rm NLO})/{\rm d}\sigma_{\rm NLO}$,
not shown in the figure. The latter is at the level of $1\%$ close to the
endpoint, as expected for corrections of ${\cal O}(\alpha)$, and grows
in absolute value only beyond it, up to about $-18\%$ in the last bin, where soft-photon effects are
enhanced as $E_{\gamma^{(h)}}\to\sqrt{s}/2$.

\section{Summary and outlook}
\label{sec:conc}
We have computed for the first time the full set of NLO corrections matched to multiphoton emission to radiative Bhabha scattering in order to provide state-of-the-art predictions at NLOPS accuracy. We have used a QED PS approach to perform the resummation of soft and collinear logarithms on top of NLO corrections and we have taken into account multiple hard bremsstrahlung exactly, by computing the matrix elements of the high-multiplicity processes $e^+ e^- \to e^+ e^- n \gamma$ with the \textsc{ALPHA} algorithm. All sources of radiation from $s$- and $t$-channel dynamics, as well as their interference, have been included in our calculation. Tree-level $Z$-exchange contributions and electroweak corrections, that are relevant for precision studies at future colliders, are presently omitted in our approach and are left to future work.

We have implemented our computation in the event generator \textsc{BabaYaga@NLO}, that can be used for simulations of radiative Bhabha scattering in a wide range of measurements. The latter include the most important analyses at present low-energy $e^+e^-$ facilities but also those specific investigations at future lepton colliders, such as luminosity monitoring studies, where $t$-channel photon exchange and QED corrections dominate. Actually, by retaining the full electron-mass dependence in all the matrix elements and by means of a dedicated phase-space parameterisation, which samples the $t$-channel peak down to vanishing scattering angles, our calculation is not restricted to configurations where both fermions are detected. It also applies to single- and no-tagging selections, in which one or both fermions are emitted at very small angles and escape detection, being the photon always observed. For these configurations, our results provide the first predictions including both exact NLO and higher-order QED corrections. 

We have validated our calculation at different levels. The one-loop virtual amplitude has been checked against \textsc{Recola} at the level of single phase-space points, finding perfect agreement. At the level of differential cross sections, we have performed a tuned comparison at NLO with \textsc{McMule} for two of the scenarios of~\cite{Aliberti:2024fpq}, finding agreement within the statistical uncertainties.

We have considered two typical scenarios inspired by experimental analyses at $\sqrt{s}=4,10\,\text{GeV}$ and we have studied the impact of QED radiative corrections on the invariant mass distribution and photon energy spectrum, being the relevant observables for the different event selections considered in this work. 

In the double-tag configuration, we have shown that NLO corrections to the invariant mass are of the order of 10\% over the full range of $M_{ee}$ with a strong enhancement of about $-70\%$ close to the upper limit of the distribution, where the SV corrections dominate. In the same region, higher-order contributions tend to compensate NLO effects, being of the order of $+10\%$, as due to multiple photon emission. In both scenarios, QED higher-order corrections have a smooth behaviour and they amount to the per-cent level.

In the single-tag event selections, NLO corrections to the energy spectrum of the hardest tagged photon are large close to the upper kinematical limit of the distribution, where the phase space of additional photon shrinks and the SV corrections give a contribution of about $-20\%$. The latter is partially compensated by multiple photon radiation as in the previous scenario, with a contribution of $+2\%$. In the remaining part of the spectrum, the corrections beyond NLO are at the few per-mille level.

When considering the no-tag case, the dominant contribution to the photon energy spectrum is affected by smooth NLO corrections and resummation effects, which are of the order of a few per-cent and a few per-mille, respectively. Large corrections occur only in a region where the LO cross section is highly suppressed due to the event selection.

Although in the present work we focused on phenomenological results at flavour factories, we remark that the present version of BabaYaga@NLO can be run also at higher energies. For example, it is possible to simulate radiative Bhabha scattering at FCC-ee or similar future colliders for luminosity measurements. However, a complete theoretical description at the electroweak scale would require the inclusion of the full electroweak contributions.

A possible extension of this work is related to the simulation of radiative Bhabha scattering in the kinematical configurations where all particles scatter in the very forward direction, being the latter relevant for the study of the beam dynamics.
More importantly, the results obtained in this study will be relevant for the calculation of QED corrections to elastic Bhabha scattering at NNLO matched to QED exponentiation, as they represent the one-loop correction to hard photon bremsstrahlung. Given the exact treatment of the two-photon matrix element, the NNLO matching will require only the inclusion of the pure two-loop corrections to $e^+e^-\to e^+e^-$. Work is in progress in this direction, along with the simulation of other QED processes of interest with the same theoretical accuracy.

\acknowledgments
We are grateful to Riccardo Aliberti and Achim Denig for useful discussions on possible applications of our code and for their valuable feedback. We thank Dean Karlen for useful correspondence on the TEEGG generator. We also thank Ijeong Na for interest in our work. We are grateful to Marco Rocco and the \textsc{McMule} team for helpful correspondence and for their support in the tuned comparison. MG acknowledges the Galileo Galilei Institute for Theoretical Physics for hospitality during the completion of this work.
AG acknowledges support by the Croatian Science Foundation~(HRZZ) project ``Beyond the Standard Model discovery and Standard Model precision at LHC Run~III'', IP-2022-10-2520. FPU is supported by the Deutsche Forschungsgemeinschaft (DFG, German Research Foundation) under the Project 396021762 and under Germany’s Excellence Strategy – EXC number 3107 – Project 533766364. Part of the development of the code and of plotting routines was carried out with the assistance of Claude Opus 5.5 (Anthropic).

\newpage
\bibliographystyle{JHEP}
\bibliography{radiative}

\end{document}